\documentclass[11pt, letter]{amsart}
\usepackage{amsthm,amsmath,amsxtra,amscd,amssymb,xypic,color,xspace,esint}
\usepackage{latexsym,amsmath,amssymb,mathrsfs}
\usepackage{amsfonts,eucal,amsthm,graphicx,color}

\usepackage{ytableau}
\usepackage{youngtab}
\usepackage{tikz-cd}
\usepackage{tikz, float}
\usepackage{hyperref}

\hypersetup{colorlinks,breaklinks,
            linkcolor = purple,
            citecolor = purple,
            urlcolor = purple,
            }

\DeclareFontFamily{U}{mathx}{\hyphenchar\font45}
\DeclareFontShape{U}{mathx}{m}{n}{
      <5> <6> <7> <8> <9> <10>
      <10.95> <12> <14.4> <17.28> <20.74> <24.88>
      mathx10
      }{}
\DeclareSymbolFont{mathx}{U}{mathx}{m}{n}
\DeclareMathSymbol{\bigtimes}{1}{mathx}{"91}

\numberwithin{equation}{section}

\newcommand{\ve}{{\varepsilon}}

\newcommand{\Hom}{\operatorname{Hom}\nolimits}
\newcommand{\End}{\operatorname{End}\nolimits}

\newcommand{\s}{\sigma}

\newcommand{\ba}{{\bf a}}

\newcommand{\bi}{{\bf i}}
\newcommand{\bj}{{\bf j}}

\newcommand{\sz}{{\sf z}}

\newcommand{\calM}{{\mathcal M}}

\newcommand{\op}{\operatorname}

\newcommand{\GL}{\op{GL}}

\newcommand {\BE} {\mathsf{E}}
\newcommand\beq{\begin{equation}}
\newcommand\eeq{\end{equation}}

\newmuskip\pFqmuskip
\newcommand*\pFq[6][8]{%
  \begingroup 
  \pFqmuskip=#1mu\relax
  \mathcode`\,=\string"8000
  \begingroup\lccode`\~=`\,
  \lowercase{\endgroup\let~}\pFqcomma
  {}_{#2}\phi_{#3}{\left(\genfrac..{0pt}{}{#4}{#5};#6\right)}%
  \endgroup
}
\newcommand{\pFqcomma}{\mskip\pFqmuskip}

\newmuskip\pPqmuskip
\newcommand*\pPq[6][8]{%
  \begingroup 
  \pPqmuskip=#1mu\relax
  \mathcode`\,=\string"8000
  \begingroup\lccode`\~=`\,
  \lowercase{\endgroup\let~}\pFqcomma
  {}_{#2}\psi_{#3}{\left(\genfrac..{0pt}{}{#4}{#5};#6\right)}%
  \endgroup
}

\theoremstyle{plain}
\newtheorem{thm}{Theorem}[section]

\theoremstyle{definition}
\newtheorem{df}[thm]{Definition}

\newenvironment{aside}{\begin{quote}\sffamily}{\end{quote}}

\newcommand {\BB}   {\mathbb B}

\newcommand {\BC}   {\mathbb C}

\newcommand {\BN}   {\mathbb N}

\newcommand {\BR}   {\mathbb R}

\newcommand {\bB}   {\mathbf{B}}
\newcommand {\bI}   {\mathbf{I}}
\newcommand {\bN}   {\mathbf{N}}

\newcommand {\bJ}   {\mathbf{J}}

\newcommand {\qe} {\mathfrak q}

\newcommand {\bK}{ \mathbf{K}}
\newcommand {\bk}{ \mathbf{k}}

\newcommand {\bz}{ \mathbf{z}}
\newcommand {\bw}{ \mathbf{w}}

\newcommand {\bS}{ \mathbf{S}}

\newcommand {\BZ}   {\mathbb Z}

\newcommand {\CalA} {\mathcal A}
\newcommand {\CalB} {\mathcal B}

\newcommand {\CalF} {\mathcal F}

\newcommand {\CalK} {\mathcal K}

\newcommand {\CalM} {\mathcal M}
\newcommand {\CalN} {\mathcal N}

\newcommand {\CalR} {\mathcal R}
\newcommand {\CalS} {\mathcal S}

\newcommand {\CalX} {\mathcal{X}}

\newcommand {\CalW} {\mathcal W}
\newcommand {\CalZ} {\mathcal{Z}}

\newcommand{\fo}{\vert\kern -.03in\_}

\newcommand {\ii} {\mathrm{i}}

 \def\p{\partial}
 \def\a{\alpha}
 \def\b{\beta}
 
 \def\th{\theta}

 \def\ve{\varepsilon}
 \def\bve{\boldsymbol{\varepsilon}}
 \def\k{\kappa}
 \def\l{\lambda}
 \def\bsl{\boldsymbol{\lambda}}
 \def\m{\mu}

 \def\r{\rho}

 \def\s{\sigma}
 \def\t{\tau}
 \def\th{\theta}

 \def\G{\Gamma}
 
 \def\d{\delta}

 \def\L{\Lambda}
 \def\O{\Omega}
 \def\o{\omega }

\begin{document}

\title{Ruijsenaars-Schneider model and defects in 5d $\CalN=1^*$ theory}
 
\author{Norton Lee$^{[a]}$}

\address{$[a]$ Quantum Universe Center, Korean Institute for Advance Study (KIAS) \\ Seoul, 02455, Republic of Korea.}
\email{nortonlee@kias.re.kr}

\begin{abstract}
We study codimension-two Gukov-Witten type monodromy defects in 5d $\CalN=1^*$ supersymmetric gauge theory compactified on a circle. 
Mathematically, the vacuum expectation value (vev) of the monodromy defect is the generating function of the equivariant Chern polynomial integrals over the moduli space of instantons on the orbifold space $\BC_1\times \BC_2/(\BZ/p\BZ)$, a.k.a affine Laumon space. 
We show that the vev of the regular monodromy defect in 5d $\CalN=1^*$ supersymmetric gauge theory is the eigenfunction of the elliptic Ruijsenaars-Schneider model in the Nekrasov-Shatashvili limit. 
\end{abstract}

\maketitle

\setcounter{tocdepth}{1}
\tableofcontents

\section{Introduction}\label{sec:intro}

The interplay between the integrable system and supersymmetric instanton counting \cite{Nekrasov:2002qd} has been a fertile research fields in recent decades, known as \emph{Bethe/Gauge correspondence}.
Supersymmetric gauge theories in 4 dimensions have an intrinsic connection \cite{DW1,Gorsky:1994dj} to the algebraic integrable system, often known as the \emph{Seiberg-Witten integrable system} after \cite{Seiberg:1994rs,Seiberg:1994aj}. 
With the help of supersymmetric localization, the correspondence is extended to the quantum case \cite{Nikita-Shatashvili,Nikita-Pestun-Shatashvili}.

In recent decades, the correspodence has been pushed further by identifying the wave function of the quantum integrable system with the instanton partition function of the supersymmetric gauge theory in the presence of an codimension-two monodromy defect \cite{Nikita:V}. 
The works are first performed for various 4d $\CalN=2$ theories and algebraic integrable system \cite{Lee:2020hfu,Jeong:2021bbh,Jeong:2023qdr,Chen:2019vvt,Jeong:2024onv}, and later extended to between relativistic algebraic integrable systems and 5d $\CalN=1$ theories compactified on a circle \cite{Lee:2023wbf,Jeong:2025yys,Lee:2024jae}. 

In this work, we focus on a specific corner of the Bethe/Gauge correspondence: The 5d $\CalN=1^*$ theory and the elliptic Ruijsenaars-Schneider model (short as eRS model) \cite{ruijsenaars1986new,ruijsenaars1987complete}.
The RS-model is a relativistic version of the elliptic Calogero-Moser-Sutherland model (short as CMS model) (See \cite{ruijsenaars1999systems} for an excellent review). 
The RS model is a one dimensional system of $N$ particles on a real line $\BR$, the Hamiltonian for the elliptic RS model is 
\begin{align}\label{eq:RS-H}
    H_{\rm eRS} = \sum_{i=1}^N \prod_{j\neq i} \frac{\theta(e^{\b m}z_i/z_j)}{\theta(z_i/z_j)} e^{\b p_i}.
\end{align}
$\beta$ acts as the inverse of speed of light. 
It has been proven that the RS model describes the Coulomb moduli space structure of 5d $\CalN=1^*$ theory with adjoint mass $\ve_3$ \footnote{Here we follow the gauge origami convention \cite{Nikita:III}} on $\BR^4\times S^1_\beta$ by identifying the Seiberg witten curve of the supersymmetric gauge theory with the spectral curve of the integrable system in early literature such as \cite{Braden:1999zpa,Hollowood:2003gr}. 

Various works have tried to build stronger connection between the elliptic integrable system and supersymmetric gauge theories beyond the the dientification of the spectral curve with the gauge theory Seiberg-Witten curve. 
The classical Lax matrix of the RS model is constructed from the gauge theory in \cite{grekov2024classical}. 

Our aim is to explore the correspondence between 5d $\CalN=1^*$ theory and eRS model to the quantum level. 
We study a codimensional-two Gukov-Witten type monodromy defect $\CalS_c$ \cite{gukwit,gukwit2} in the 5d gauge theory defined by singular boundary condition along a surface, which can be modeled by an orbifold construction.
The vacuum expectation value of the monodromy defect $\CalS_c$ is the generating function of the equivariant Chern polynomial integrals over the moduli space of instanton on the orbifold space, a.k.a affine Laumon space \cite{Nikita:IV,neguct2018affine,finkelberg2010quantization,Nawata:2014nca}

In particular, 
we prove that the vev of the monodromy defect $\langle \CalS_c \rangle$ in the Nekrasov-Shatashivili limit $\ve_2\to 0$ 
\begin{align}
    \psi(\bz;\ve_1) = \lim_{\ve_2\to 0} \langle \CalS_c \rangle
\end{align}
is the wave function of the quantum eRS model
\begin{align}
    \hat H_{\rm eRS} \psi(\bz) = E \psi(\bz). 
\end{align}
with $m=\ve_1+\ve_3$ and $\ve_1=\hbar$ being the Planck constant. 

Our work is in parallel to what has been done for the elliptic Calogero-Moser (eCM) system in \cite{Nikita:V}. 

\subsection*{Outline}

The paper is organized as follows.
In section ~\ref{sec:SUSY} we give an review on 5d $\CalN=1^*$ theory. 
We then introduce the monodromy defect to the 5d supersymmetric gauge theory in section~\ref{sec:monodromy}. 
In section \ref{sec:qq-char} we introduce the $qq$-character observable to the supersymmetric gauge theory via gauge origami construction, both with and without the presence of the monodromy defect. 
In section~\ref{sec:DS} we use the analytic properties of the fractional $qq$-character to prove that the regular monodromy defect is the eigenfunction of the Ruijsenaars-Schneider model. 
We end this paper with a summary in section \ref{sec:summary}. 

The definition of relevent functions are listed in Appendix \ref{sec:functions}.
The detail computations can be found in Appendix \ref{sec:partition} and \ref{sec:CalA}. 

\subsection*{Acknowledgments}
The author would like to thank Andre Grekov, Saebyeok Jeong, Peter Koroteev, Nikita Nekrasov for discussions. 
The author would like to thank Kevli-IPMU for the hospitality where part of the project is done.  
The work of NL is supported in part by the Institute for Basic Science under the project IBS-R003-D1 and in part by KIAS grant QP113001 via the Quantum Universe Center at Korea Institute for Advance Study. 


\section{Elliptic Ruijsenaars-Schneider model and $\CalN=1^*$ theory}\label{sec:SUSY}

The elliptic Ruijsenaar-Schneider (eRS) model, which is an one-dimensional relativistic quantum mechanical system of $N$ particles with the Hamiltonian of the form
\begin{align}
    \hat H_{\rm eRS} = \sum_{i=1}^N \prod_{j\neq i} \frac{\theta(e^{m}z_i/z_j)}{\theta(z_i/z_j)} e^{-i\hbar z_i\p_{z_i}}, 
\end{align}
is closely related to 5d $\CalN=1^*$ supersymmetric gauge theory on $\BR^4 \times S^1$. 

Classically, the integrable system encodes the integrable structure of the supersymmetric gauge theory moduli space by identifying the spectral curve of the former with the Seiber-Witten curve of the later \cite{Braden:1999zpa,Hollowood:2003gr}.  

In this paper, our aim is to extend several direction of the quantum version of this correspondence from various new results in gauge theory. 


\subsection{The 5d $\CalN=1^*$ partition function}

The five-dimensional supersymmetric gauge theory we consider is the $\CalN=1^*$ supersymmetric $U(N)$ gauge theory on $\BR^4\times S^1$.
It is characterized by a complexified gauge coupling 
\[
    \t = \frac{4\pi \ii }{g^2} + \frac{\vartheta}{2\pi},~ \qe = e^{2\pi \ii \t}, 
\]
the $\Omega$-background parameter $\bve=(\ve_1,\ve_2)$ and adjoint hypermultiplet of mass $\ve_3$. 
For later convenience, we also denote $\ve_4=-\ve_1-\ve_2-\ve_3$. 
On the Coulomb branch the adjoint scalar of the vectormultiplet takes non-trivial expectation value which breaks the gauge group $U(N)$ to its maximal torus. 
The vacuum is characterized by the Coulomb moduli parameters $\ba=(a_1,\dots,a_N)$. 

Let us recall the ADHM construction of the instanton moduli space: Let $\bN=\BC^N$, $\bK=\BC^k$ and consider the moduli space $\calM_{N,k}$ of matrices
\[
    (B_1,B_2,I,J),~ B_1,B_2 \in \operatorname{End}(\bK),~ I\in \operatorname{Hom}(\bN,\bK),~ J\in \operatorname{Hom}(\bK,\bN),
\]
obeying the following equation and stability condition
\begin{align*}
    & [B_1,B_2] + IJ = 0, \\
    & \text{Stability: } \bK = \BC[B_1,B_2] I(\bN).
\end{align*}
modulo the symmetry
\[
    (B_1,B_2,I,J) \to (g^{-1}B_1g,g^{-1}B_2 g,g^{-1}I,Jg),~ g\in \GL(\bK). 
\]

\begin{df}
    The space  
    \begin{align}
        \calM_{N,k} = \m_\BC^{-1}(0)^\text{Stable} / \GL(\bK)
    \end{align}
    is called the moduli space of instanton. 
\end{df}

The symmetry
\[
    \mathsf H = U(N) \times U(1)^2_{\bve} 
\]
has a maximal torus ${\mathsf T}_{\mathsf H}$ that acts naturally on the instanton moduli space $\CalM_{N,k}$, allowing for further equivariant localization of the finite dimensional integral. As a result, the partition function is computed to be the rational function in the equivariant parameter $\xi\in \operatorname{Lie}({\mathsf T}_{\mathsf H})$:
\begin{align}
    \CalZ_k(\xi) = \int _{\CalM_{N,k}} ^{{\mathsf T}_{\mathsf H}} 1. 
\end{align}
The equivariant localization reduces the partition function $\CalZ_k$ to a sum over the fixed points $\CalM_{N,k}^{\mathsf T_{\mathsf H}}$ with respect to $\mathsf T_{\mathsf H}$.  
The fixed points are classified by $N$ copies of Young diagrams $\bsl=(\l^{(1)},\dots,\l^{(N)})$. Each Young diagram $\l^{(\a)}$ for $\a=1,\dots,N$ is labeled by row vector $\l^{(\a)}=(\l^{(\a)}_1,\l^{(\a)}_2,\dots)$ with non-negative entries such that 
\[
    \l_i^{(\a)} \geq \l_{i+1}^{(\a)} ,~ i=1,2,\dots . 
\]

Let us briefly explain the notation used to write down the instanton partition function. We denote
\begin{equation}\label{eq:ADHM-data}
    \bN = \sum_{{\alpha}=1}^N {a_{\alpha}}~,~ \bK = \sum_{{\alpha}=1}^L \sum_{(i,j)\in \l^{({\alpha})}} {a_{\alpha}}q_1^{i-1}q_2^{j-1}~.~ 
\end{equation}
The character $\bS$ of the universal bundle is 
\begin{align}
    \bS = \bN - P_{12}\bK.
\end{align}
We define $Y$-function \cite{Nikita:I} by
\begin{align}\label{def:Y-func}
    Y(X) = \BE \left[ -X\bS^* \right].
\end{align}
The exponentiated $\O$-deformation parameters are
\begin{align}
    q_a = e^{\ve_a},~ P_a = 1 - q_a,~ P_{12} = P_1P_2.
\end{align}
As usual, for a virtual character 
\[ {\chi} = \sum_{i} n_i {w_i} , \]
we denote by
\[ {\chi}^{*} = \sum_{i} n_i  {w_i}^{-1}  \] 
the dual character. 
The pseudo measure of the instanton partition function is best written using the operation of 
\emph{plethystic exponent} $\BE$, which converts the additive Chern characters into multiplicative Chern classes
\begin{equation}\label{def:E-operator}
    \BE \left[ \sum_{I} \pm w_I \right] = \prod_{I} (1-w_{I})^{\mp}~
\end{equation}
For ${\boldsymbol{\lambda}}$ the pseudo measure is computed by
\begin{align}
    \CalZ[\bsl] = \BE \left[ -\frac{P_3\bS\bS^*}{P_{12}^*} \right]
\end{align}

The localization equates the supersymmetric partition function of the $\Omega$-deformed $\hat{A}_0$ $U(N)$ theory with the conventional partition function of the grand canonical ensemble
\begin{equation}
    \CalZ_{\widehat A_0} = \sum_{{\boldsymbol{\lambda}}} \qe^{|{\boldsymbol{\lambda}}|} \CalZ[{\boldsymbol{\lambda}}]~.
\end{equation}

\section{Affine Laumon space}\label{sec:monodromy}

Local or non-local BPS observables in 5d $\CalN=1^*$ theory can be inserted into the path integral. 
If such an observable is compatible with the $\O$-deformation, it pass to the equivariant K-theory classes on the instanton moduli space by supersymmetric localization. 
The equivariant localization then leads to the observables on the ensemble of fixed points on the instanton moduli space, enumerated by $N$-tuples of Yang diagrams $\bsl$. 

In this note we consider codimension-two monodromy defect in the 5d $\CalN=1^*$ theory, imposed by the singular behavior of vector fields on the codimension-two locus. 
Such a theory can be modeled by placing the 5d gauge theory on a orbifold $\BC_{\ve_1} \times \BC_{\ve_2}/(\BZ/p\BZ) \times S^1$, where the generator $\zeta$ acts on the complex coordinates by
\begin{align}\label{eq:orbifold}
    (\sz_1,\sz_2) \mapsto (\sz_1,\zeta\sz_2).
\end{align}
The surface defect is characterized by a coloring function $c:[N]=\{1,\dots,N\} \to \BZ/p\BZ$ that assigns a representation $\CalR_{c(\a)}$ of $\BZ/p\BZ$ to each color $\a=1,\dots,N$.

Now we introduce the orbifold \eqref{eq:orbifold} as a surface operator placed along $\BR^2=\BC_1$ with coordinate $\sz_1$, i.e. the surface is defined by the equation $\sz_2=0$ \cite{Kanno:2011fw}. 

We define the affine Laumon space $\CalM_{p,\bk}$ \cite{Nikita:IV,neguct2018affine,finkelberg2010quantization,Nawata:2014nca} as a fixed point set in $\calM_{N,k}$ under the following $\BZ/p\BZ$ action
\begin{align}\label{eq:act-Laumon}
    \zeta: (B_1,B_2,I,J) \to (B_1,\zeta B_2,I \d,\zeta \d^{-1}J)
\end{align}
with 
\[
    \d = \text{diag}(\zeta,\zeta^2,\cdots,\zeta^{p-1},\zeta^p=1).
\]
This action arises from the corresponding $\BZ/p\BZ$ action on the base and multiplication of the framing isomorphism by $\d$. 

For a point on $\CalM_{N,k}$ represented by the quadruple $(B_1,B_2,I,J)$ to be fixed under the action \eqref{eq:act-Laumon} there exists an element $\O_\bK=T_\bK(\zeta)\in \GL(\bK)$, $\O_\bN = T_\bN(\zeta) \in \GL(\bN)$ such that the equivariance condition holds: 
\begin{align}\label{eq:equivariance}
    (B_1,\zeta B_2,I \d,\zeta \d^{-1}J) = (\O_\bK^{-1} B_1 \O_\bK,\O_\bK^{-1} B_2 \O_\bK, \O_\bK^{-1} I \O_\bN, \O_N^{-1} J \O_\bK).
\end{align}
$\O_\bK$ is unique by the freeness of $\GL(\bK)$. This means the assignment of $\zeta \to \O_\bK$ determines a homomorphism $\BZ/p\BZ \to \GL(\bK)$. 
The conjugacy class of $\O_\bK$ is independent of the choice of representative $(B_1,B_2,I,J)$.
The fixed point set $\CalM^{\BZ/p\BN}_{N,k}$ breaks into connected components, corresponding to different decomposition of $\hat\bK$ into the weight space of $\BZ/p\BZ$ action on $\O_\bK$. The framing space $\hat\bN$ is also decomposed into the corresponding weight space as:
\begin{align}
\begin{split}
    & \hat\bN = \bigoplus_{\o=0}^{p-1} \bN_\o \otimes \CalR_\o,~ \bN_\o = \BC^{|c^{-1}(\o)|} ,~\\
    & \hat\bK = \bigoplus_{\o=0}^{p-1} \bK_\o \otimes \CalR_\o,~ 
\end{split}
\end{align}
with $\CalR_\o$, $\o=0,1,\dots,p-1$, $\o+p\equiv \o$, being the one-dimensional irreducible representation of $\BZ/p\BZ$. 
We denote
\[
    k_\o = \dim (\bK_\o),~ n_\o = \dim(\bN_\o),~ \sum_{\o=0}^{p-1} n_\o = N.
\]
The generator $\zeta$ acts via
\begin{align}
    T_{\CalR_\o}(\zeta) = \zeta^\o = e^{\frac{2\pi i \o}{p}}
\end{align}
\eqref{eq:equivariance} implies that the operators $(B_1,B_2,I,J)$ decompose into $(B_{1,\o})_{\o=0}^{p-1}$, $(B_{2,\o})_{\o=0}^{p-1}$, $(I_\o)_{\o=0}^{p-1}$, $(J_\o)_{\o=0}^{p-1}$, with 
\begin{align}
\begin{split}
    B_{1,\o}: \bK_{\o} \to \bK_\o~,&~ B_{2,\o}:\bK_{\o-1} \to \bK_{\o}~,~\\
    I_{\o}: \bN_{\o} \to \bK_\o~,&~ J_\o:\bK_{\o} \to \bN_{\o+1}~.
\end{split}
\end{align}
with fixed vector spaces $\bK_0,\dots\bK_{p-1}$ of dimension $\bk=(k_0,\dots,k_{N-1})$ and identification of $\bK_{N}=\bK_0$.
The resulting quiver is called a \emph{chain-saw quiver.}

The quadruplet $(B_{1,\o},B_{2,\o},I_\o,J_\o)$ is an element in the space of linear maps
\begin{align}
    M_{\bk} = \bigoplus_{\o=0}^{p-1} \left[ \End(\bK_\o) \oplus \Hom(\bK_\o,\bK_{\o+1}) \oplus \Hom(\bN_\o,\bK_\o) \oplus \Hom(\bK_\o,\bN_{\o+1}) \right]
\end{align}
We define the moment map
\begin{align}
    \m_{\BC} : M_{\bk} \to \bigoplus_{\o=0}^{p-1} \Hom(\bK_\o,\bK_{\o+1})
\end{align}
by the formula 
\begin{align}\label{eq:C-moment-frac}
    \m_\BC = (\m_{\BC,\o})_{p=0}^{p-1},~\mu_{\BC,\o} = B_{1,\o+1} B_{2,\o} - B_{2,\o}B_{1,\o} + I_{\o+1}J_{\o} 
\end{align}
Also denote
\[
    \GL(\bk) := \GL(\bK_0) \times \cdots \times \GL(\bK_{N-1}) 
\]
which acts naturally on $M_\bk$ by
\begin{align}
\begin{split}
    (g_\o)_{\o\in \BZ/p\BZ}: (B_{1,\o},B_{2,\o},I_{\o},J_{\o})_{\o\in \BZ/p\BZ} 
    \mapsto (g_\o B_{1,\o} g_\o^{-1} ,g_{\o}B_{2,\o}g_{\o-1}^{-1},g_\o I_{\o},J_{\o} g_\o^{-1})_{\o\in \BZ/p\BZ}
\end{split}
\end{align}

The affine Laumon space is then described by the following
\begin{df}
    The space 
    \begin{align}
        \CalM_{p,\bk} = \m_\BC^{-1}(0)^s / \GL(\bk)
    \end{align}
    is called affine Laumon space, where the stablity condition 
    \begin{align}\label{eq:stability-frac}
        \bigoplus_{\o\in \BZ/p\BZ} \hat\bK_\o = \BC[B_1,B_2] \bigoplus_{\o\in \BZ/p\BZ} I_\o(\hat\bN_\o)
    \end{align}
    are quadruple which the vector spaces $\bK_\o$ are generated by the action of $B_1$ and $B_2$ on the image of $I$: 
\end{df}

The fix point set $(\calM_{p,\bk})^{\mathsf T}$ under the maximal torus of the symmetry group is classified by the \emph{colored partition} $\left\{ \hat\bsl = (\hat\l^{(\a)})_{\a=0}^{N-1} \mid |\hat\l^{(\o)}| = k_\o,~ \o\in \BZ/p\BZ \right\}$, where each $\hat\l^{(\a)}$ is a Yang diagram in which the Box $\Box_{(i,j)}$ at the $i$-th row and $j$-th column carries the $\BZ/p\BZ$ weight $c(\a)+j-1$. 
The total number of boxes of $\BZ/p\BZ$-weight $\o$ in $\hat\bsl$ is exactly $k_\o$. 
The $\bK_\o$ vector space defines a tautological bundles over the chain-saw quiver veriety, whose covariant Chern characters at a fixed point $\hat\bsl$ are given by
\begin{align}
    \hat\bK_\o[\hat\bsl] = \sum_{\a=1}^{N} \hat{a}_{c(\a)} \sum_{\substack{(i,j) \in \hat\l^{(\a)} \\ c(\a)+j-1 \equiv \o }} q_1^{i-1} \hat q_2^{j-1}
\end{align}
The universal bundle 
\[
    \hat\bS = \bigoplus_{\o\in \BZ/p\BZ} \hat\bS_\o \CalR_\o
\]
is decomposed into direct sum of $p$ virtual bundles according to the weight of $\BZ/p\BZ$, whose equivariant Chern character for a given fix point $\hat\bsl$ is
\begin{align}
    \hat\bS_\o[\hat\bsl] = \hat\bN_\o - P_1 \hat\bK_\o[\hat\bsl] + P_1\hat\bK_{\o-1}[\hat\bsl],~ \o\in \BZ/p\BZ 
\end{align}

By localization the path integral of the 5d $\CalN=1^*$ theory on the orbifold reduces to a finite dimensional integral over the affine Laumon space $\calM_{p,\bk}$ of instantons on the orbifold, which can be conveniently expressed as projection to the $\BZ/p\BZ$-invariants as
\begin{align}\label{eq:part-orbi}
    \widehat\CalZ_{\widehat A_0} = \sum_{\hat\bsl} \prod_{\o=0}^{p-1} \hat\qe_\o^{k_\o} \BE \left[ -\frac{P_3 \hat\bS\hat\bS^*}{\hat P_{12}^*} \right]^{\BZ/p\BZ}. 
\end{align}
where $[\cdots]^{\BZ/p\BZ}$ denotes the projection to the $\BZ/p\BZ$-weight zero part. 
$\hat\qe_\o$ is the fractional gauge coupling, which counts the instantons carrying $\BZ/p\BZ$-weight $\o$.

The chain-saw variety defining the affine Laumon space $\CalM_{p,\bk}$ can be viewed as a fiber over the usual ADHM quiver variety. 
Specifically speaking, there exists a natural projection $\rho:\calM_{p,\bk} \to \calM_{N,k_{p-1}}$ by
\begin{gather}
    \bK = \bK_{p-1},~ \bN = \bigoplus_{\o\in \BZ/p\BZ} \bN_\o \nonumber \\
    \bB_1  = B_{1,p-1},~ \bB_2 = B_{2,p-1} \cdots B_{2,1} B_{2,0},~ \\
    \bI= \sum_{\o=0}^{p-1} B_{2,p-1} B_{2,p-2} \cdots B_{2,\o+1} I_{\o},~ \bJ=\sum_{\o=0}^{\o-1} J_{\o} B_{2,\o} \cdots B_{2,1} B_{2,0} \nonumber
\end{gather}
It is straightforward to see that \eqref{eq:C-moment-frac} implies the usual ADHM complex moment map condition
we arrive at
\begin{align}
    [\bB_1,\bB_2] + \bI\bJ = 0. 
\end{align}
The stability condition also follows from \eqref{eq:stability-frac} 
\begin{align}
    \bK =\BC[\bB_1,\bB_2] \bI(\bN)
\end{align}
Finally, the symmetry group $\GL(k_{p-1}) \subset \GL(\bk)$ acts by
\begin{align}
    g_{p-1}: (b_1,b_2,i,j) \mapsto (g_{p-1}b_1g_{p-1}^{-1},g_{p-1}b_2g_{p-1}^{-1},g_{p-1}i,jg_{p-1}^{-1}).
\end{align}
Accordingly, the equivariant integration over $\calM_{p,\bk}$ can be broken into integration over the bulk $\calM_{N,k_{p-1}}$ and the integration over the fiber of the projection $\rho$. Namely
\begin{align}
    \widehat\CalZ_{\widehat A_0} =  \int _{\calM_{p,\bk}}^{\mathsf{T}_{\mathsf H}} 1 = \int _{\calM_{N,k_{p-1}}}^{\mathsf{T}_{\mathsf H}} \CalS = \langle \CalS \rangle \CalZ_{\widehat A_0}
\end{align}
The projection $\r:\calM_{p,\bk} \to \CalM_{N,k_{p-1}}$ descends to the level of the fixed points, which we will still denote as $\rho(\hat\bsl) = \bsl$. 
This projection between the colored partition to a non-colored one is given by \cite{Lee:2020hfu,Jeong:2018qpc}
\begin{align}
    \l^{(\a)}_i = \left\lfloor \frac{\hat{\l}^{(\a)}_i + c(\a)}{p} \right\rfloor ,~ 1\leq i \leq l\left( \hat\l^{(\a)} \right) .
\end{align}

\subsection{Shifted moduli}
For later convenience, we scale $\ve_2 \to \frac{\ve_2}{p}$ and define the shift moduli parameter by
\[
    \hat{a}_\alpha - \frac{\ve_2}{p}c(\a) := a_{c(\a)}.
\]
The shifted parameters are neutral with respect to the orbifold action. They are therefore the proper parameters of the gauge theory living on the ordinary $\BC^2_{12}$ with the surface defect.
All the ADHM characters can be expressed in terms of the shifted moduli
\begin{equation}
\begin{split}
    \hat\bN & = \sum_{\omega=0}^{p-1} q_2^{\frac{\omega}{p}} N_\omega \CalR_\omega, \ N_\omega = \sum_{c({\alpha})=\omega} e^{a_{\omega}}, ~ \bN = \sum_{\o=0}^{p-1} N_\o,~ \\
    \hat\bK & = \sum_{\omega=0}^{p-1} q_2^{\frac{\omega}{p}} K_\omega \CalR_\omega, \ K_\omega = \sum_{{\alpha}=1}^{N} e^{a_{\alpha}} \sum_{\substack{ (i,j) \in {\boldsymbol{\lambda}}^{({\alpha})} \\ c({\alpha})+j-1 = \omega+pL}} q_1^{i-1} q_2^L~,  
\end{split}
\end{equation}
We abuse the notation here by using the same notation for the vector space and its character. 
The collection of boxes of specific color is denoted by
\begin{align}
    {\CalK}_{\omega} & = \{ \a,(i,j) \ | \ \a \in [L], \ (i,j) \in \l^{(\a)} , \ c(\a)+j-1 \equiv \omega \ \text{mod}(p) \} 
\end{align}
with $k_\o = |\CalK_\o|$. 
The $\Omega$-deformation parameters are
\[
    \hat{q}_1 = q_1 \CalR_0, \ \hat{q}_2 = q_2^{\frac{1}{p}} \CalR_1, \ \hat{q}_3 = q_3 \CalR_{0}, \ \hat{q}_4 = q_4 \CalR_{-1}.
\]
With the above understanding the resulting universal character takes the form
\begin{gather}
    \hat\bS = \hat\bN - \hat{P}_{12} \hat\bK =  \sum_{\omega=0}^{p-1} q_2^{\frac{\omega}{p}} S_\omega \CalR_\omega, 
\end{gather}
where
\begin{align}
\begin{split}
    & S_\o = N_\o - P_1K_{\o} + P_1K_{\o-1},~ \o=1,\dots,p-1 \\
    & S_0 = N_0 - P_1K_{0} + q_2P_1K_{p-1}.
\end{split}
\end{align}
The character of the universal sheaf $\bS$ is obtained by summing over the fractional characters $S_\o$
\begin{align}\label{eq:universal-sheaf}
    \bS = \sum_{\o=0}^{p-1} S_{\o} = \bN - P_{12} K_{p-1}
\end{align}

We define fractional $Y$-function:
\begin{align}
    Y_\o(X) = \BE \left[ -XS_\o^* \right]
\end{align}
so that the bulk $Y$-function \eqref{def:Y-func} is a product of all fractional $Y_\o(X)$ by virtue of \eqref{eq:universal-sheaf}:
\begin{align}\label{eq:bulk-Y}
    Y(X) = \prod_{\o\in \BZ/p\BZ} Y_\o(X).
\end{align}

\subsection{Factorization of the fixed-point measure}
The fractional coupling $(\hat\qe_\o)_{\o\in \BZ/p\BZ}$ counts the number of fractional instantons of type $\o$, $\hat\qe_{\o+p}\equiv\hat\qe_\o$. The bulk coupling is recovered by
\[
    \qe = \hat \qe_0 \hat \qe_1\cdots \hat\qe_{p-1}.
\]
We define the fractional variables
\begin{align}
    \hat\qe_\o = \frac{z_{\o+1}}{z_\o},~ z_{\o+p}= \qe z_{\o}.
\end{align}

The $\BZ/p\BZ$-invariant part of the $\CalN=1^{*}$ character \eqref{eq:part-orbi} is
\begin{align}
\begin{split}
    & \widehat\CalZ
    = \sum_{\bsl} \qe^{|\bsl|} \CalZ[\bsl] \sum_{\hat\bsl \in \rho^{-1}(\bsl)} \prod_{\o\in \BZ/p\BZ} z_{\o}^{k_{\o-1}-k_{\o}}  \widehat\CalZ_{\rm defect}[\hat\bsl] 
\end{split}
\end{align}
The first factor is the fix-point measure of the bulk $U(N)$ $\hat A_0$ quiver gauge theory with adjoint mass $\ve_3$.
\begin{align}
    \widehat\CalZ_{\rm defect} = \BE \left[ \frac{P_3}{P_1^*} \sum_{\o<\o'}^{N-1} S_\o S_{\o'}^* \right]. 
\end{align}
Now, the partition function can be expressed in the following form by treating the defect
contributions as observable:
\begin{align}
    \widehat\CalZ = \sum_{\bsl} \qe^{|\bsl|} \CalZ[\bsl] \CalS_c[\bsl] = \langle \CalS_c \rangle \CalZ 
\end{align}
where
\begin{align}
    \CalS_c[\bsl] = \sum_{\hat\bsl\in \rho^{-1}(\bsl)} \prod_{\o\in \BZ/p\BZ} z_\o ^{k_{\o-1}-k_\o} \widehat\CalZ_{\rm defect}.
\end{align}

When $p=N$, the coloring function can be chosen to be bijective.
In particular, one can always choose 
\begin{align}\label{eq:regular-coloring}
    c(\a) = \a-1
\end{align}
for bijective coloring function, as any other coloring function is just up to a permutation. We call the orbifold surface defect with a bijective coloring function a \emph{regular defect}. 

\section{$qq$-characters}\label{sec:qq-char}




We study special codimension-four defect in the five dimensional $\CalN=1$ supersymmetric gauge theories known as $qq$-character \cite{Nikita:I}. 
The $qq$-character originates from the configuration of crossed D-branes in string theory, whose low energy description is the \emph{gauge origami} \cite{Nikita:II,Nikita:III,NaveenNikita}. 
Equivalently, we may couple a 1d fermionic degree of freedom to the compactified $S^1$, introducing a half-BPS Wilson loop. The $qq$-character is the generating function of the expectation value of the Wilson loop \cite{Kim:2016qqs}. 

In this section, we briefly review the gauge origami and the gauge theory defect it provides. 
We consider type IIB string theory on 10 dimensional worldvolume $Z \times \BC^\times$, where $Z$ is a Calabi-Yau 4-fold that we choose at our need. For the construction of the $qq$-character, we choose $Z = \BC^4$. We can implement the $\Omega$-deformation, with the associated exponentiated $\O$-background parameters denoted by $q_a$, $a=1,2,3,4$ associated with the rotation. They are constrained by $q_1q_2q_3q_4=1$ to preserve supersymmetry. 

\subsection{Bulk}

We consider two stacks of D3 branes: $n_{12}=N$ stacks of regular D3-branes wrapping $\BC^2_{12}$, a single stack of regular D3-brane wrapping $\BC^2_{34}$. 
The moduli space of the D(-1)-brane on these stacks gives the moduli space of the crossed instanton \cite{Nikita:III}, on which the framing bundles of the D3-brane is defined.

Due to the theory being compactified on a circle of radius $R$, the real scalar $\s^\BR$ in the vector multiplet get argumented by the holonomy of the gauge field, yielding a complex scalar
\begin{align}
    \s^\BC = \s^\BR - \frac{\ii}{R} \int _{S^1} A,
\end{align}
with the periodicity $\s^\BC \sim \s^\BC + \frac{2\pi\ii}{R}$ induced by the large gauge transformation. We define
the $\BC^\times$-valued Coulomb parameter by the vacuum expectation value of $X=\exp R \s^\BC$. 

The equivalent Chern character for these boundles are given by
\begin{gather}
    N_{12} = \sum_{\a=1}^N {a_\a},~ N_{34}  = X. 
\end{gather}

The single D3 brane wrapping $\BC^2_{34}$ gives a $U(1)$ theory on the transverse $\BC^2_{34}$ space. It instanton configuration is labeled by a single Yang diagram $\m=(\m_1,\m_2,\dots)$ with non-negative entries satisfying 
\[
    \m_{\bi} \geq \m_{\bi+1},~ \bi=1,2,\dots.
\]
We denote
\[
    \bK_{34} = \sum_{(\bi,\bj)\in \m} X q_3^{\bi-1}q_4^{\bj-1},~ \bS_{34} = X - P_3 P_4 \bK_{34}.
\]
Along with the ADHM data on the physical $\BC^2_{12}$ space \eqref{eq:ADHM-data}, 
the gauge origami partition function is 
\begin{align}\label{eq:GO-part}
\begin{split}
    \CalZ_{\rm GO} & = \sum_{\bsl,\m} \qe^{|\bsl|+|\m|} \BE \left[ -\frac{P_3\bS\bS^*}{P_{12}^*} - \frac{P_1\bS_{34}\bS_{34}^*}{P_{34}^*} - q_1q_2\bS_{34}\bS^* \right] \\
    & = \sum_{\bsl} \qe^{|\bsl|} \CalZ[\bsl] \CalX(X)[\bsl] \\
    & = \langle \CalX(X) \rangle \CalZ. 
\end{split}
\end{align}
The $qq$-character obervable takes the form
\begin{align}\label{eq:bulk-qq}
    \CalX(X)[\bsl] = Y(Xq_1q_2)[\bsl] \sum_\m B[\m] \prod_{(\bi,\bj)\in \m} \frac{Y(X\s_{(\bi,\bj)}q_3^{-1})[\bsl]Y(X\s_{(\bi,\bj)}q_4^{-1})[\bsl]}{Y(X\s_{(\bi,\bj)})[\bsl]Y(X\s_{(\bi,\bj)}q_3^{-1}q_4^{-1})[\bsl]}
\end{align}
where $\s_{(\bi,\bj)} = q_3^{\bi-1}q_4^{\bj-1}$ and
\begin{align}
    B[\m] = \qe^{|\m|} \BE \left[ P_1 \sum_{(\bi,\bj)\in \m} q_3^{l_{\bi\bj}+1}q_4^{-a_{\bi\bj}} + q_3^{-l_{\bi\bj}}q_4^{a_{\bi\bj}+1} \right] 
\end{align}
is the $U(1)$ instanton pseudo measure on the transverse $\BC^2_{34}$ space. 
Here $a_{\bi\bj}=\m_\bi-\bj$ denotes the "arm" associated with a given box $(\bi,\bj)\in \m$, $l_{\bi\bj}=\m^T_\bj-\bi$ is the "leg" associated with the same box.  

By the compactness of the crossed instanton moduli space \cite{Nikita:II,NaveenNikita}, the left hand side of \eqref{eq:GO-part} $\langle \CalX(X) \rangle$ can only have poles at $X=0,\infty$. Namely, it is a Laurant polynomial in $X$. 

\subsection{Fractional}
We replace the worldvolume of type IIB string theory by $Z=\BC^4/\G_{24}$, where the generator of $\G_{24}=\BZ/p\BZ$ acts by the weight $(0,+1,0,-1)$. For a general coloring function $c:[N] \to \BZ/p\BZ$, we denote  
\begin{align}
    \hat\bN_{12} = \sum_{\o'=0}^{p-1} N_{\o'} q_2^{\frac{\o'}{p}} \CalR_{\o'},~ \hat\bN_{34} = X q_2^{\frac{\o}{p}} \CalR_\o
\end{align}
The gauge origami partition function picks up the $\BZ/p\BZ$ invariant contribution under the action of $\G_{24}=\BZ/p\BZ$. Through straightforward but tedious computation, we obtain
\begin{align}
    \widehat\CalZ_{\rm GO} = \sum_{\hat\bsl} \prod_{\o=0}^{p-1} \hat\qe_\o^{k_\o} \widehat\CalZ_{\rm defect}[\hat\bsl] \CalX_\o(X)[\hat\bsl] = \langle\!\langle \CalX_\o(X) \rangle\!\rangle \widehat \CalZ
\end{align}
The fractional $qq$-character $\CalX_\o(X)$ takes the form
\begin{align}\label{eq:frac-qq}
    \CalX_\o(X)[\hat\bsl]
    = Y_{\o+1}(Xq_3^{-1}q_4^{-1})[\hat\bsl] \sum_\m \BB_\o[\m] \prod_{(\bi,\bj)\in \m} \frac{Y_{\o+1-\bj}(X\s_{(\bi,\bj)}q_3^{-1})[\hat\bsl]Y_{\o+2-\bj}(X\s_{(\bi,\bj)}q_4^{-1})[\hat\bsl]}{Y_{\o+1-\bj}(X\s_{(\bi,\bj)})[\hat\bsl]Y_{\o+2-\bj}(X\s_{(\bi,\bj)}q_3^{-1}q_4^{-1})[\hat\bsl]}. 
\end{align}
with 
\begin{align}\label{def:BBo}
    \BB_\o[\m] = \prod_{\o'} \qe_{\o'}^{k_{\o+\o'}^{34}} \BE \left[ P_1 \sum_{(\bi,\bj)\in \m} q_3^{l_{\bi\bj}+1} \hat q_4^{-a_{\bi\bj}} + q_3^{-l_{\bi\bj}} \hat q_4^{a_{\bi\bj}+1} \right]^{\BZ/p\BZ} . 
\end{align}
Here we denote
\begin{align}
    k_\o^{34}(\m) = \{(\bi,\bj)\in \m\mid 1-\bj \equiv \o \mod p\}
\end{align}
All color indices in \eqref{eq:frac-qq} are understood modulo $p$. The expectation value of the fractional $qq$-character is analytic in $\log X$. 
Equivalently, it can only have poles at $X=0$ or $X=\infty$. 
This regularity statement is the unconditional source of the
non-perturbative Dyson--Schwinger identities.  The further conversion of
these identities into closed differential equations is a separate problem.

\section{Bethe/Gauge correspondence}\label{sec:DS}

We now specialize to $p=N$ and to the regular coloring \eqref{eq:regular-coloring}. 
The Dyson-Schwinger equation of the supersymmetric partition function translate to the regularity of the $qq$-character: 
The expectation value of the fractional $qq$-character is analytic in $\log X$, in particular it is a degree 1 polynomial in $X$:
\begin{align}
    \langle\!\langle \CalX_\o(X) \rangle\!\rangle = C_\o^{(0)} (1 - C_\o^{(1)} X)
\end{align}
The value of $C_\o^{(0)}$ can be obtained by taking $X<<1$ limit: 
\[
    [X^0] \langle\!\langle \CalX_\o(X) \rangle\!\rangle  = \sum_\m \BB_\o[\m] = \BB_\o.
\]
The value of $C_\o^{(1)}$ can be obtained by taking $X>>1$ limit: 
\begin{align}\label{eq:qq-large-X-coeff1}
    C_\o^{(1)}=-\frac
    1{\BB_\o} [X] \langle\!\langle \CalX_\o(X) \rangle\!\rangle  
    = \langle \!\langle q_1^{k_\o-k_{\o+1}}a_{\o+1}^{-1} q_3^{-1}q_4^{-1} \rangle\!\rangle = e^{\widehat p_{\o+1}} q_3^{-1} q_4^{-1}\widehat\CalZ 
\end{align}
where $\hat p_{\o}$ are first degree differential operators
\[
    \widehat p_{\o} = \ve_1 z_{\o}\frac{\p}{\p z_{\o}} - \log a_\o .
\]
Alternatively, we expand $\CalX_\o(X)$ in the small $X$ limit and read off the coefficient of $X^1$:
\begin{align}\label{eq:qq-small-X-coeff1}
    [X] \CalX_\o(X) 
    = \sum_\m \BB_\o[\m] \left[ - q_3^{-1}q_4^{-1} S_{\o+1}^* + (1-q_3^{-1}) \sum_{(\bi,\bj)\in \m} \s_{(\bi,\bj)} \left(S_{\o+1-\bj}^* - q_4^{-1} S_{\o+2-\bj}^* \right) \right]
\end{align}
The expectation value gives 
\begin{align}
\begin{split}
    C_\o^{(1)} & = - \frac{1}{\BB_\o}[X]\langle\!\langle \CalX_\o(X) \rangle\!\rangle \\
    & = \frac{1}{\BB_\o} \sum_\m \BB_\o[\m] \left[ - q_3^{-1}q_4^{-1} \langle\!\langle S_{\o+1}^*\rangle\!\rangle + (1-q_3^{-1}) \sum_{(\bi,\bj)\in \m} \s_{(\bi,\bj)} \left(\langle\!\langle S_{\o+1-\bj}^*\rangle\!\rangle - q_4^{-1} \langle\!\langle S_{\o+2-\bj}^*\rangle\!\rangle \right) \right] ,~
\end{split}
\end{align}
Using the property of the $U(1)$ fractional instanton $\BB_\o$ on the transverse $\BC^2_{34}$ plane, we rewrite the right hand side by 
\begin{align}
\begin{split}
    & \frac{1}{\BB_\o} \sum_\m \BB_\o[\m] \left[ - q_3^{-1}q_4^{-1} \langle\!\langle S_{\o+1}^* \rangle\!\rangle + (1-q_3^{-1}) \sum_{(\bi,\bj)\in \m} \s_{(\bi,\bj)} \left(\langle\!\langle S_{\o+1-\bj}^* \rangle\!\rangle - q_4^{-1} \langle\!\langle S_{\o+2-\bj}^* \rangle\!\rangle \right) \right]\\
    & = q_3^{-1}q_4^{-1}\frac{(\qe;\qe)_\infty}{(q_4^{-1}\qe;\qe)_\infty} \prod\limits_{k=1}^{N-1} \frac{ (\frac{z_{\o+1}}{z_{\o+1-k}};\qe)_\infty }{(q_4^{-1}\frac{z_{\o+1}}{z_{\o+1-k} };\qe)_\infty}  \sum_{n=0}^{N-1} \CalA_{\o+1,\o+1-n} \langle\!\langle S_{\o+1-n}^* \rangle\!\rangle 
\end{split}
\end{align}
where the coefficients $\CalA_{\o+1,\o+1-n}$ are given by
\begin{multline}
    \CalA_{\o+1,\o+1-n} = q_4^n\frac{z_{\o+1}}{z_{\o+1-n}}  
    \frac{\prod\limits_{k=1}^{n-1}\left(1-q_4^{-1}\frac{z_{\o+1}}{z_{\o+1-k}}\right)}{\prod\limits_{k=1}^n\left( 1-\frac{z_{\o+1}}{z_{\o+1-k}}\right)}
    \\
    \times P_4 ^*\pFq{N}{N-1}{\left\{ q_4^{-1}\frac{z_{\o+1}}{z_{\o+1-k}} \qe^{\d_{k<n}} \right\}_{k=1}^{N-1},q_4^{-1}\qe }{\left\{ \frac{z_{\o+1}}{z_{\o+1-k}} \qe^{\d_{k\leq n}} \right\}_{k=1}^{N-1}}{\qe;q_4^N\qe} ,~ n=1,\dots,N-1 \\
    \CalA_{\o+1,\o+1}=
    \pFq{N}{N-1}{\left\{ q_4^{-1}\frac{z_{\o+1}}{z_{\o+1-k}} \right\}_{k=1}^{N-1}, q_4^{-1}}{\left\{ \frac{z_{\o+1}}{z_{\o+1-k}} \right\}_{k=1}^{N-1}}{\qe;q_4^N\qe}. 
\end{multline}
Here ${}_N\phi_{N-1}$ is the basic hypergeometric function defined in \eqref{def:pFq}. 
See Appendix.~\ref{sec:CalA} for the computation details obtaining $\CalA_{\o+1,\o+1-n}$.

Once we take the expectation value, the different expansion shall give the same coefficient $C_\o^{(1)}$. 
Combining \eqref{eq:qq-large-X-coeff1} and \eqref{eq:qq-small-X-coeff1} gives non-trivial relations on the defect partition function:
\begin{align}\label{eq:qq-DSeq}
\begin{split}
    e^{\hat p_{\o+1}} \widehat\CalZ_{\widehat A_0}  
    & =  \frac{(\qe;\qe)_\infty}{(q_4^{-1}\qe;\qe)_\infty} \prod\limits_{k=1}^{N-1} \frac{ (\frac{z_{\o+1}}{z_{\o+1-k}};\qe)_\infty }{(q_4^{-1}\frac{z_{\o+1}}{z_{\o+1-k} };\qe)_\infty}  \sum_{n=0}^{N-1} \CalA_{\o+1,\o+1-n} \langle\!\langle S_{\o+1-n}^* \rangle\!\rangle \widehat\CalZ_{\widehat A_0}  ,~ 
\end{split}
\end{align}
for all $\o \in \BZ_N$. 

\subsection{$N=2$ case}\label{sec:N=2}
We aim to find the appropriate linear combination of \eqref{eq:qq-DSeq} to combine the $S_{0,1}^*$ to the dual of universal sheaf $\bS^*=S_0^*+S_1^*$ \eqref{eq:universal-sheaf}.   
We use Heine's continuous relation \eqref{eq:Heine_continuous} of the ${}_2\phi_1$ function to rewrite $\CalA_{\o+1,\o}$, $\o=0,1$:
\begin{multline*}
    \CalA_{\o+1,\o}  
    = q_4 \frac{z_{\o+1}}{z_\o} \frac{1-q_4^{-1}}{1-\frac{z_{\o+1}}{z_\o}} \pFq{2}{1}{\frac{z_{\o+1}}{z_\o}q_4^{-1},q_4^{-1}\qe}{\frac{z_{\o+1}}{z_\o}\qe}{\qe;q_4^2\qe}  \\
    = \pFq{2}{1}{q_4^{-1}\frac{z_{\o+1}}{z_\o},q_4^{-1}}{\frac{z_{\o+1}}{z_\o}}{\qe;\qe q_4^{2}} - \pFq{2}{1}{\frac{z_{\o+1}}{z_\o}q_4^{-1}\qe^{-1}, q_4^{-1}}{\frac{z_{\o+1}}{z_\o}}{\qe;q_4^{2}\qe}  
\end{multline*}
The second term can be written using $q$-Gauss formula \eqref{eq:q-Gauss}:
\[
    \CalA_{\o+1,\o}  
    = \CalA_{\o+1,\o+1} - \frac{\left(q_4 \qe;\qe \right)_\infty \left( q_4 \frac{z_{\o+1}}{z_\o};\qe \right)_\infty }{\left( \frac{z_{\o+1}}{z_\o};\qe \right)_\infty \left( q_4^2\qe;\qe\right)_\infty} 
\]
We obtain the equations:
\begin{align}
\begin{split}
      \frac{(q_4^{-1}\frac{z_{\o+1}}{z_{\o} };\qe)_\infty}{ (\frac{z_{\o+1}}{z_{\o}};\qe)_\infty }  e^{\hat p_{\o+1}} \widehat\CalZ = \frac{(\qe;\qe)_\infty}{(q_4^{-1}\qe;\qe)_\infty}\left[ -\CalA_{\o+1} \langle \bS^* \widehat\CalZ \rangle  + \frac{\left(q_4 \qe;\qe \right)_\infty \left( q_4 \frac{z_{\o+1}}{z_\o};\qe \right)_\infty }{\left( \frac{z_{\o+1}}{z_\o};\qe \right)_\infty \left( q_4^2\qe;\qe\right)_\infty} \langle S_{\o}^* \widehat\CalZ \rangle \right],~ \o=0,1.
\end{split}
\end{align}
We consider the linear combination:
\begin{multline}
    \left[ \frac{(q_4\frac{z_{2}}{z_{1} };\qe)_\infty}{ (\frac{z_{2}}{z_{1}};\qe)_\infty } \frac{(q_4^{-1}\frac{z_{1}}{z_{0} };\qe)_\infty}{ (\frac{z_{1}}{z_{0}};\qe)_\infty } e^{\hat p_1} +  \frac{(q_4\frac{z_{1}}{z_{0} };\qe)_\infty}{ (\frac{z_{1}}{z_{0}};\qe)_\infty } \frac{(q_4^{-1}\frac{z_{2}}{z_{1} };\qe)_\infty}{ (\frac{z_{2}}{z_{1}};\qe)_\infty } e^{\hat p_2} \right] \widehat\CalZ \\
    = \frac{(\qe;\qe)_\infty}{(q_4^{-1}\qe;\qe)_\infty } \left[ \frac{(q_4\qe;\qe)_\infty}{(q_4^2\qe;\qe)_\infty}  \frac{(q_4\frac{z_{2}}{z_{1} };\qe)_\infty}{ (\frac{z_{2}}{z_{1}};\qe)_\infty }\frac{(q_4\frac{z_{1}}{z_{0} };\qe)_\infty}{ (\frac{z_{1}}{z_{0}};\qe)_\infty }- \frac{(q_4\frac{z_{2}}{z_{1} };\qe)_\infty}{ (\frac{z_{2}}{z_{1}};\qe)_\infty } \pFq{2}{1}{q_4^{-1}\frac{z_1}{z_0},q_4^{-1}}{\frac{z_1}{z_0}}{\qe;q_4^2\qe} \right. \\
    \left. - \frac{(q_4\frac{z_{1}}{z_{0} };\qe)_\infty}{ (\frac{z_{1}}{z_{0}};\qe)_\infty } \pFq{2}{1}{q_4^{-1}\frac{z_2}{z_1},q_4^{-1}}{\frac{z_2}{z_1}}{\qe;q_4^2\qe} \right] \langle \bS^* \widehat\CalZ \rangle 
\end{multline}
Denote $\d=\frac{z_1}{z_0}$. Therms on RHS involving the basic hypergeometric functions are
\[
    \frac{(q_4\qe/\d;\qe)_\infty}{(\qe/\d;\qe)_\infty} \pFq{2}{1}{q_4^{-1}\d,q_4^{-1}}{\d}{\qe;q_4^2\qe} + \frac{(q_4\d;\qe)_\infty }{(\d;\qe)_\infty} \pFq{2}{1}{q_4^{-1}\qe/\d,q_4^{-1}}{\qe/\d}{\qe;q_4^2\qe}.
\]
Applying the second Heine's transformation \eqref{eq:Heine_transformation} on the two basic hypergeometric functions ${}_2\phi_1$ gives the following
\begin{multline*}
    \frac{(q_4\qe/\d;\qe)_\infty}{(\qe/\d;\qe)_\infty} \frac{(q_4\d,q_4\qe;\qe)_\infty }{(\d,q_4^2\qe;\qe)_\infty } \pFq{2}{1}{\qe,q_4^{-1}}{q_4\qe}{\qe;q_4\d} + \frac{(q_4\d;\qe)_\infty }{(\d;\qe)_\infty} \frac{(q_4\qe/\d,q_4\qe;\qe)_\infty }{(\qe/\d,q_4^2\qe;\qe)_\infty } \pFq{2}{1}{\qe,q^{-1}_4}{q_4\qe}{\qe;\qe q_4/\d} \\
    = \frac{(q_4\d,q_4\qe/\d,q_4\qe;\qe)_\infty }{(\d,\qe/\d,q_4^2\qe;\qe)_\infty } \left[ \pFq{2}{1}{\qe,q_4^{-1}}{q_4\qe}{\qe;q_4\d} + \pFq{2}{1}{\qe,q^{-1}_4}{q_4\qe}{\qe;\qe q_4/\d} \right]
\end{multline*}
We notice that the terms in the bracket can be written as
\begin{multline*}
    \pFq{2}{1}{\qe,q_4^{-1}}{q_4\qe}{\qe;q_4\d} + \pFq{2}{1}{\qe,q^{-1}_4}{q_4\qe}{\qe;\qe q_4/\d} \\
    = \sum_{n=0}^\infty \frac{(q_4^{-1};\qe)_n}{(q_4\qe;\qe)_n} (q_4\d)^n + \sum_{n=0}^\infty \frac{(q_4^{-1};\qe)_n}{(q_4\qe;\qe)_n} (\d/q_4\qe)^{-n} \\
    = \sum_{n=0}^\infty \frac{(q_4^{-1};\qe)_n}{(q_4\qe;\qe)_n} (q_4\d)^n + \sum_{n=0}^\infty \frac{(q_4^{-1};\qe)_{-n} }{(q_4\qe;\qe)_{-n}} \frac{(-q_4^{-1})^n}{(-q_4\qe)^n} (\d/q_4\qe)^{-n} \\
    = 1 + \sum_{n=-\infty}^\infty \frac{(q_4^{-1};\qe)_n}{(q_4\qe;\qe)_n} (q_4\d)^n = 1 + \pPq{1}{1}{q_4^{-1}}{\qe q_4}{\qe;q_4\d}.
\end{multline*}
Rewrite ${}_1\psi_1$-function using Ramanujan's summation \eqref{eq:Ramanujan}
\[
    \pPq{1}{1}{q_4^{-1}}{\qe q_4}{\qe;q_4\d}=\frac{(\d,\qe/\d,\qe,q_4^2\qe;\qe)_\infty }{(q_4\d,q_4\qe/\d,q_4\qe,q_4\qe;\qe)_\infty }.
\]
Hence
\begin{multline}
    \frac{(q_4\qe/\d;\qe)_\infty}{(\qe/\d;\qe)_\infty} \pFq{2}{1}{q_4^{-1}\d,q_4^{-1}}{\d}{\qe;q_4^2\qe} + \frac{(q_4\d;\qe)_\infty }{(\d;\qe)_\infty} \pFq{2}{1}{q_4^{-1}\qe/\d,q_4^{-1}}{\qe/\d}{\qe;q_4^2\qe} \\
    = \frac{(\qe;\qe)_\infty}{(q_4\qe;\qe)_\infty } + \frac{(q_4\d,q_4\qe/\d,q_4\qe;\qe)_\infty }{(\d,\qe/\d,q_4^2\qe;\qe)_\infty }.
\end{multline}
We conclude 
\begin{align}
    \left[ \frac{\th(q_4^{-1}\frac{z_1}{z_0})}{\th(\frac{z_1}{z_0})} e^{\hat p_1} + \frac{\th(q_4^{-1}\frac{z_2}{z_1})}{\th(\frac{z_2}{z_1})} e^{\hat p_2} \right] \widehat\CalZ = \frac{(\qe;\qe)_\infty^2}{(q_4\qe;\qe)_\infty (q_4^{-1}\qe;\qe)_\infty} \langle \bS^*\widehat\CalZ \rangle 
\end{align}

\subsection{The final push}
For general $N$, denote
\begin{align}
\begin{split}
    \CalF_{\o'}(\bz) & = \sum_{\o=1}^{N} \prod_{k=1}^{N-1} \frac{\left( \qe q_4\frac{z_{\o-k}}{z_{\o}} ;\qe \right)_\infty}{\left( \qe\frac{z_{\o-k}}{z_{\o}};\qe \right)_\infty } \CalA_{\o,\o'}(\bz) : \widehat\BC^N \to \widehat\BC\\
\end{split}
\end{align}
$\CalF_{\o}(\bz)$ is an entire function of $\bz=(z_0,\dots,z_{N-1}) \in \widehat\BC^N$. 
We consider the linear combination of
\begin{align}
\begin{split}
    \sum_{\o=1}^{N} \prod_{k=1}^{N-1} \frac{\th(q_4^{-1}\frac{z_{\o}}{z_{\o-k}})}{\th(\frac{z_{\o}}{z_{\o-k}})} e^{\hat p_{\o}} \widehat\CalZ = \frac{(\qe;\qe)_\infty}{(q_4^{-1}\qe;\qe)_\infty} \sum_{\o=1}^{N} \CalF_{\o}(\bz)  \langle\!\langle S_{\o}^* \rangle \!\rangle \widehat\CalZ
\end{split}
\end{align}

We will prove the following important theorem:
\begin{thm}
    The functions $\CalF_\o(\bz)=\CalF_\o$ are constants for all $\o\in \BZ_N$. 
\end{thm}

\paragraph{\it Proof:}
We will show that the function $\CalF_\o(\bz)$ has no poles everywhere on $\widehat\BC^N$. At first glance,
\begin{multline*}
    \CalF_{\o}(\bz) = \sum_{n=0}^{N-1} q_4^n\frac{z_{\o+n}}{z_{\o}} (1-q_4^{-1})^{\d_{n>0}}  \prod_{k=1}^{N-1} \frac{\left( \qe q_4\frac{z_{\o+n-k}}{z_{\o+n}} ;\qe \right)_\infty}{\left( \qe\frac{z_{\o+n-k}}{z_{\o+n}};\qe \right)_\infty } 
    \frac{\prod\limits_{k=1}^{n-1}\left(1-q_4^{-1}\frac{z_{\o+n}}{z_{\o+n-k}}\right)}{\prod\limits_{k=1}^n\left( 1-\frac{z_{\o+n}}{z_{\o+n-k}}\right)}
    \\
    \times \pFq{N}{N-1}{\left\{ q_4^{-1}\frac{z_{\o+n}}{z_{\o+n-k}} \qe^{\d_{k<n}} \right\}_{k=1}^{N-1},q_4^{-1}\qe^{\d_{n>0}} }{\left\{ \frac{z_{\o+n}}{z_{\o+n-k}} \qe^{\d_{k\leq n}} \right\}_{k=1}^{N-1}}{\qe;q_4^N\qe} 
\end{multline*}
seems to have simple poles at $z_{\o'}=\qe^L z_{\o'-l}$ for any $\o'=\o,\dots,\o+N-1$, $l=1,\dots,N-1$, and $L\geq 0$. 
The only terms involving residue computation at $z_{\o'}=\qe^Lz_{\o'-l}$ are $\o+n=\o'$:
\begin{multline*}
    \lim_{z_{\o'}\to \qe^Lz_{\o'-l}} (1-\qe^L \frac{z_{\o'-l}}{z_{\o'}}) \prod_{k=1}^{N-1} \frac{( \qe q_4\frac{z_{\o'-k}}{z_{\o'}} ;\qe )_\infty}{( \qe\frac{z_{\o'-k}}{z_{\o'}};\qe )_\infty } q_4^{\o'-\o}\frac{z_{\o'}}{z_{\o}} \\
    \sum_{n=0}^\infty \frac{(q_4^{-1};\qe)_{n+\d_{\o'>\o}}}{(\qe;\qe)_n} \prod_{k=1}^{N-1} \frac{(q_4^{-1}\frac{z_{\o'}}{z_{\o'-k}};\qe)_{n+\d_{k<\o'-\o}}}{(\frac{z_{\o'}}{z_{\o'-k}};\qe)_{n+\d_{k\leq \o'-\o}}} (q_4^N\qe)^n \\
    = \frac{(q_4\qe^{1-L};\qe)_\infty}{(\qe^{1-L};\qe)_{L-1}(\qe;\qe)_\infty} \prod_{\substack{k=1 \\ k\neq l}}^{N-1} \frac{(\qe^{1-L}q_4\frac{z_{\o'-k}}{z_{\o'-l}};\qe)_\infty}{(\qe^{1-L}\frac{z_{\o'-k}}{z_{\o'-l}})_\infty} q_4^{\o'-\o} \frac{z_{\o'}}{z_\o} \\
    \sum_{n=0}^\infty \frac{(q_4^{-1};\qe)_{n+\d_{\o'>\o}}}{(\qe;\qe)_n} \frac{(q_4^{-1}\qe^L;\qe)_{n+\d_{l<\o'-\o}}}{(\qe^L;\qe)_{n+\d_{l\leq \o'-\o}}} \prod_{\substack{k=1\\k\neq l}}^{N-1} \frac{(q_4^{-1}\qe^L\frac{z_{\o'-k}}{z_{\o'-l}};\qe)_{n+\d_{k<\o'-\o}}}{(\qe^L\frac{z_{\o'-k}}{z_{\o'-l}};\qe)_{n+\d_{k\leq \o'-\o}}} (q_4^N\qe)^n \\
    = q_4^{\o'-\o} \frac{z_{\o'}}{z_{\o}} \sum_{n=0}^\infty  (q_4^N\qe)^n \prod_{k=1}^{N-1} r^{(1)}_{k,n} ({z_{\o'-k}}/{z_{\o'-l}}) 
\end{multline*}
where poles come from the $q$-Pochhammer function, and $\o+n=\o'-l$:
\begin{multline*}
    \lim_{z_{\o'}\to \qe^Lz_{\o'-l}} (1-\qe^L \frac{z_{\o'-l}}{z_{\o'}}) \prod_{k=1}^{N-1} \frac{( \qe q_4\frac{z_{\o'-l-k}}{z_{\o'-l}} ;\qe )_\infty}{( \qe\frac{z_{\o'-l-k}}{z_{\o'-l}};\qe )_\infty } q_4^{\o'-l-\o}\frac{z_{\o'-l}}{z_{\o}} \\
    \sum_{n=0}^\infty \frac{(q_4^{-1};\qe)_{n+\d_{\o'-l>\o}}}{(\qe;\qe)_n} \prod_{k=1}^{N-1} \frac{(q_4^{-1}\frac{z_{\o'-l}}{z_{\o'-l-k}};\qe)_{n+\d_{k<\o'-l-\o}}}{(\frac{z_{\o'-l}}{z_{\o'-l-k}};\qe)_{n+\d_{k\leq \o'-l-\o}}} (q_4^N\qe)^n\\
    = \frac{(q_4\qe^L;\qe)_\infty}{(\qe^L;\qe)_\infty} \prod_{\substack{k=1\\k\neq N-l}}^{N-1} \frac{(\qe q_4\frac{z_{\o'-l-k}}{z_{\o'-l}};\qe)_\infty}{(\qe\frac{z_{\o'-l-k}}{z_{\o'-l}};\qe)_\infty} q_4^{\o'-l-\o} \frac{z_{\o'-l}}{z_{\o'}} \\
    \sum_{n=0}^\infty \frac{(q_4^{-1};\qe)_{n+L}}{(\qe;\qe)_{n+L}} \frac{(q_4^{-1}\qe^{1-L};\qe)_{L-1}(q_4^{-1};\qe)_n}{(\qe^{1-L};\qe)_{L-1}(\qe;\qe)_n} \prod_{\substack{k=1\\k\neq N-l}}^{N-1} \frac{(q_4^{-1}\frac{z_{\o'-l}}{z_{\o'-l-k}};\qe)_{n+\d_{k<\o'-l-\o}}}{(\frac{z_{\o'-l}}{z_{\o'-l-k}};\qe)_{n+\d_{k\leq\o'-l-\o}}} (q_4^N\qe)^{n+L} \\
    = q_4^{\o'-l-\o} \frac{z_{\o'}}{z_{\o}} \sum_{n=0}^\infty  (q_4^N\qe)^n \prod_{k=1}^{N-1} r^{(2)}_{k,n} \left(\frac{z_{\o'-k}}{z_{\o'-l}}\right) 
\end{multline*}
where poles come from the basic hypergeometric function. 

At the $n$-th summation, the term that do not involve fractional couplings are  
\begin{multline*}
    r^{(1)}_{l,n}(1) = {\qe^L}\frac{(q_4\qe^{1-L};\qe)_\infty}{(\qe^{1-L};\qe)_{L-1}(\qe;\qe)_\infty} \frac{(q_4^{-1};\qe)_{n+\d_{\o'>\o}}}{(\qe;\qe)_n} \frac{(q_4^{-1}\qe^L;\qe)_{n+\d_{l<\o'-\o}}}{(\qe^L;\qe)_{n+\d_{l\leq \o'-\o}}} \\
    = \frac{\qe ^L (q_4\qe^L;\qe)_\infty(q_4^{-1};\qe)_{n+\d_{\o'>\o}}(q_4^{-1}\qe^L;\qe)_{n+\d_{l<\o'-\o}}}{(\qe^{1-L};\qe)_{L-1}(\qe;\qe)_\infty(\qe;\qe)_n(\qe^L;\qe)_{n+\d_{l\leq\o'-\o}}}\times (q_4\qe^{1-L};\qe)_{L-1}(q_4;\qe)_L\\
\end{multline*}
and 
\begin{multline*}
    r^{(2)}_{l,n}(1) =
    \frac{(q_4\qe^L;\qe)_\infty}{(\qe^L;\qe)_\infty} \frac{(q_4^{-1};\qe)_{n+L}}{(\qe;\qe)_{n+L}}\frac{(q_4^{-1}\qe^{1-L};\qe)_{L-1}(q_4^{-1};\qe)_n}{(\qe^{1-L};\qe)_{L-1}(\qe;\qe)_{n+\d_{\o'>\o}}} q_4^{2n-1}\qe^{n+L} \\
    = \frac{\qe ^L (q_4\qe^L;\qe)_\infty(q_4^{-1};\qe)_{n}(q_4^{-1}\qe^L;\qe)_n}{(\qe^{1-L};\qe)_{L-1}(\qe;\qe)_\infty(\qe;\qe)_n(\qe^L;\qe)_{n+\d_{l\leq\o'-\o}}}\times (q_4^{-1};\qe)_{L} (q_4^{-1}\qe^{1-L};\qe)_{L-1} q_4^{2L}\qe^L
\end{multline*}
Direct computation gives
\[
    r^{(2)}_{l,n}(1) = -q_4 r^{(1)}_{l,n}(1).
\]
As for the fractional coupling dependent terms, we have
\[
    r^{(1)}_{k,n} \left(\frac{z_{\o'-k}}{z_{\o'-l}}\right)  = \frac{(\qe^{1-L}q_4\frac{z_{\o'-k}}{z_{\o'-l}};\qe)_\infty}{(\qe^{1-L}\frac{z_{\o'-k}}{z_{\o'-l}})_\infty} \frac{(q_4^{-1}\qe^L\frac{z_{\o'-k}}{z_{\o'-l}};\qe)_{n+\d_{k<\o'-\o}}}{(\qe^L\frac{z_{\o'-k}}{z_{\o'-l}};\qe)_{n+\d_{k\leq \o'-\o}}} 
\]
and 
\[
    r^{(2)}_{k,n} \left(\frac{z_{\o'-k}}{z_{\o'-l}}\right)  = 
    \begin{cases}
        \frac{(\qe q_4\frac{z_{\o'-k}}{z_{\o'-l}};\qe)_\infty}{(\qe\frac{z_{\o'-l-k}}{z_{\o'-l}};\qe)_\infty} \frac{(q_4^{-1}\frac{z_{\o'-l}}{z_{\o'-l-k}};\qe)_{n+\d_{k-l<\o'-l-\o}}}{(\frac{z_{\o'-l}}{z_{\o'-l-k}};\qe)_{n+\d_{k-l\leq\o'-l-\o}}} & k\geq l\\
        \frac{(q_4\frac{z_{\o'-k}}{z_{\o'-l}};\qe)_\infty}{(\frac{z_{\o'-k}}{z_{\o'-l}};\qe)_\infty} \frac{(\qe q_4^{-1}\frac{z_{\o'-l}}{z_{\o'-k}};\qe)_{n+\d_{k-l<\o'-l-\o}}}{(\qe\frac{z_{\o'-l}}{z_{\o'-k}};\qe)_{n+\d_{k-l\leq\o'-l-\o}}} & k\leq l
    \end{cases} 
    ~= r_{k,n}^{(1)} \left(\frac{z_{\o'-k}}{z_{\o'-l}}\right)  q_4^{\d_{k<l}}
\]
Combining all contributions gives
\[
    \underset{z_{\o'}=\qe^Lz_{\o''}}{\rm Res} \CalF_{\o}(\bz) 
    = q_4^{\o'-\o} \frac{z_{\o'}}{z_{\o}} \sum_{n=0}^\infty  (q_4^N\qe)^n \left[\prod_{k=1}^{N-1} r^{(1)}_{k,n} \left(\frac{z_{\o'-k}}{z_{\o'-l}}\right)  + q_4^{-l} \prod_{k=1}^{N-1} r^{(2)}_{k,n} \left(\frac{z_{\o'-k}}{z_{\o'-l}}\right) \right] 
    =0
\]
for any $\o',\o''=0,\dots,N-1$, $L\geq 0$.

Furthermore, the function $\CalF_\o(\bz)$ is degree zero of all fractional couplings $(z_0,\dots,z_{N-1})$. It is easy to check that $\CalF_{\o}(\bz)$ does not have pole at any $z_{\o}=0,\infty$. 
We conclude that $\CalF_{\o}(\bz)$ is a bounded entire function on $\bz\in \widehat\BC^N$. By Liouville's theorem $\CalF_\o(\bz) = \CalF_\o$ is a constant. 
\hfill $\square$ \\

Send $z_\o \to \infty$ while keeping the other $z_{\o+n}$, $n=1,\dots,N-1$, finite. This gives 
\begin{multline*}
    \CalF_{\o} = \lim_{z_\o \to \infty} \CalF_{\o}(\bz) \\
    = \lim_{z_\o \to \infty }  \prod_{k=1}^{N-1} \frac{\left( \qe q_4\frac{z_{\o-k}}{z_{\o}} ;\qe \right)_\infty}{\left( \qe\frac{z_{\o-k}}{z_{\o}};\qe \right)_\infty } \pFq{N}{N-1}{\left\{ q_4^{-1}\frac{z_{j}}{z_{j-k}}  \right\}_{k=1}^{N-1},q_4^{-1} }{\left\{ \frac{z_{j}}{z_{j-k}}  \right\}_{k=1}^{N-1}}{\qe;q_4^N\qe} \\
    = \lim_{z_{\o}\to \infty} \sum_{n=0}^\infty \frac{(q_4^{-1};\qe)_n}{(\qe;\qe)_n}\prod_{k=1}^{N-1} \frac{(q_4^{-1}\frac{z_\o}{z_{\o-k}};\qe)_n}{(\frac{z_\o}{z_{\o-k}};\qe)_n} (q_4^N\qe)^n \\
    = \sum_{n=0}^{\infty} \frac{(q_4^{-1};\qe)_n}{(\qe;\qe)_n} (q_4\qe)^n = \frac{(\qe;\qe)_\infty}{(q_4\qe;\qe)_\infty}
\end{multline*}
for all $\o=0,\dots,N-1$. 
We conclude that
\begin{align}\label{eq:RS-H-almost}
\begin{split}
    \sum_{\o=1}^{N} \prod_{\o'\neq \o} \frac{\th(q_4^{-1}\frac{z_{\o}}{z_{\o'}})}{\th(\frac{z_{\o}}{z_{\o'}})} q_4^{N-\o} e^{\hat p_\o} \widehat\CalZ_{\widehat A_0} 
    & =\frac{(\qe;\qe)_\infty}{(q_4^{-1}\qe;\qe)_\infty} \frac{(\qe;\qe)_\infty}{(q_4\qe;\qe)_\infty} \sum_{\o=0}^{N-1} \langle\!\langle S^*_{\o}  \rangle\!\rangle \widehat\CalZ \\
    & =\frac{\th'(1,\qe)}{P_4^*\th(q_4^{-1};\qe)} \langle\!\langle \bS^* \rangle\!\rangle \widehat\CalZ
\end{split}
\end{align}
where $\bS^*$ is the bulk sheaf dual character \eqref{eq:universal-sheaf}. We denote
\begin{align}
    \Psi(\bz) = \prod_{\o=0}^{N-1} z_\o ^{\frac{1}{\ve_1}(\log a_\o + \ve_4(N-\o))} \widehat\CalZ
\end{align}
such that $\Psi(\bz)$ obeys
\begin{align}\label{eq:RS-eigen-almost}
    \hat H_{\rm RS} \Psi(\bz) = \frac{\th'(1,\qe)}{P_4^*\th(q_4^{-1};\qe)} \langle\!\langle \bS^* \rangle\!\rangle \Psi (\bz)
\end{align}
$\hat H_{\rm RS}$ is the quantum elliptic Ruijsenaars-Schneider Hamiltonian \eqref{eq:RS-H} with the mass parameter $m=-\ve_4$. 
In the $q_2 \to 1$ limit
\begin{align}
    \lim_{q_2 \to 1} \Psi(\bz) = e^{\frac{\widetilde\CalW(\ba)}{\log q_2}} \psi(\bz) 
\end{align}
where 
\begin{align}
    \widetilde\CalW(\ba) = \lim_{q_2\to 1} \log q_2 \times \log \CalZ_{\widehat A_0}
\end{align}
is the twisted superpotential of the 5d $\CalN=1^*$ theory. We say that the ensemble in the bulk instanton partition function $\CalZ_{\widehat A_0}$ is dominated by the \emph{limit shape configuration} $\boldsymbol\Lambda$, defined by
\begin{align}
    \CalZ[\boldsymbol\L] = e^{\frac{\widetilde\CalW(\ba)}{\log q_2}}.
\end{align}
The RHS of \eqref{eq:RS-eigen-almost} in the $q_2 \to 1$ limit becomes
\[
    \lim_{q_2 \to 0} \langle\!\langle \bS^* \rangle\!\rangle \Psi(\bz) = e^{\frac{\widetilde\CalW(\ba)}{\log q_2}} \bS^*[\boldsymbol\L] \psi(\bz).
\]
We conclude that \eqref{eq:RS-eigen-almost} becomes the eigenvalue equation of the Ruijsenaars-Schneider model:
\begin{align}
    \hat H_{\rm eRS} \psi(\bz) = \frac{\th'(1,\qe)}{\th(q_4^{-1};\qe)} \frac{\bS^* [\boldsymbol\L]}{P_4^*}  \psi(\bz) .
\end{align}





\section{Discussion}\label{sec:summary}

In this paper, we prove the defect partition function to be the wavefunction of the elliptic Ruijsenaar-Schneider model. 
Our computation relies on the regularity property of the fractional $qq$-character. Using both large and small parameter expansions on the expectation value of the fractional $qq$-character, it translates to non-trivial first order difference equations obeyed by the defect partition function.
We take a cleaver linear combination of these first order difference equations such that on one end we recover the elliptic Ruijsenarr-Schneider Hamiltonian acting on the defect partition function, and on the other end combined into the correlator between dual bulk universal sheaf and the monodromy defect.

We give a detailed computation for the $N=2$ case, in which various transformations are performed for the basic hypergeometric functions ${}_2\phi_1$ and ${}_1\psi_1$.  
Due to the complexity of the elliptic functions, we instead rely on the Liouville theorem for the general rank $N$ computation to show that the linear combination $\CalF_\o(\bz)$ is a constant. 

Let us end this note by pointing out some future directions. 

\subsection*{The Lax formalism and Q-functions}

In other Bethe/Gauge correspondence system, such as Toda, $q$-deformed Toda \cite{Lee:2023wbf}, XXX spin chain \cite{Lee:2020hfu,Jeong:2023qdr} and XXZ \cite{Jeong:2025yys} spin chains, the defect partition function has been shown to be the shared wavefunction of all the conserving Hamiltonians of the algebraic integrable system. 
This is usually proven by constructing the quantum Lax matrices of the integrable system directly from the supersymmetric gauge theories. 
We should extend the construction of classical Lax matrix of RS model from 5d $\CalN=1^*$ theory studied in \cite{grekov2024classical} to the quantum level, in parallel to how the quantum Krichever’s Lax matrix for eCM model is constructed from 4d $\CalN=2^*$ theory \cite{Grekov:2023fek}. 

\subsection*{The quantum Knizhnik-Zamalodchikov equations}

The relation between the quantum Knizhnik-Zamalodchikov equation (qKZ-equation) \cite{Frenkel:1991gx} and the Ruijsenaars-Schneider model is a quantum/elliptic version of the Matsuo-Cherednik correspondence \cite{matsuo1992integrable,cherednik1994integration}. It states that the summation over the solution of qKZ vector solution gives the eigenfunction of the Ruijsenarrs-Schneider system \cite{Zabrodin:2017sqp}. 
In the case of elliptic RS model, the $R$-matrix is defined based on the Felder elliptic quantum group $E_{\t,\eta}(\mathfrak{gl}_N)$ \cite{felder1996algebraic,felder1997elliptic}. 
We propose that the monodromy defect in the 5d $\CalN=1^*$ theory corresponds to a solution of quantum Knizhnik-Zamalodchikov for the Felder elliptic quantum group $E_{\t,\eta}(\mathfrak{gl}_N)$ \cite{felder1997elliptic}.

\appendix

\section{Special functions}\label{sec:functions}
\subsection{$q$-Pochhammer function}
\begin{align}
    (z;\qe)_n = \prod_{j=1}^{n} (1-z\qe^{j-1}).
\end{align}
\begin{align}
    (z\qe^l;\qe)_\infty = \frac{(z;\qe)_\infty }{(z;\qe)_l}
\end{align}
\begin{align}
    (z;\qe)_{-n} = \frac{1}{(z\qe^{-n};\qe)_n} = \frac{ (-\qe/z)^n \qe^{\left( \substack{n\\2} \right)} }{(\qe/z;\qe)_n}
\end{align}
\begin{align}
    (a_1,\dots,a_r;\qe)_n = (a_1;\qe)_n (a_2;\qe)_n \cdots (a_n;\qe)_n 
\end{align}
$q$-Binomial theorem:
\begin{align}
    \sum_{n=0}^\infty \frac{(a;\qe)_n}{(\qe;\qe)_n} z^n = \frac{(az;\qe)_\infty}{(z;\qe)_\infty}
\end{align}
\subsection{$\th$-function}
\begin{align}
    \theta(z;\qe) = (\qe;\qe)_\infty  (z;\qe)_\infty (\qe z^{-1};\qe)_\infty.
\end{align}
Pseudo-periodicity
\begin{align}
    \th(z\qe;\qe) = -z^{-1} \th(z;\qe).
\end{align}
\begin{align}
    \theta'(1;\qe) = \left.z\frac{d}{dz} \th(z;\qe)\right|_{z=1} = (\qe;\qe)^3_\infty
\end{align}

\subsection{Basic hypergeometric function}
${}_{r+1}\phi_s$ functions:
\begin{align}\label{def:pFq}
    \pFq{r+1}{s}{a_0,a_1,\dots,a_r}{b_1,\dots,b_s}{\qe;z} = \sum_{n=0}^\infty \frac{(a_0,a_1,\dots,a_r;\qe)_n}{(b_1,\dots,b_s,\qe;\qe)_n} \left( (-1)^n \qe^{\left( \begin{smallmatrix}
        n \\ 2
    \end{smallmatrix} \right)}  \right)^{s-t} z^n
\end{align}
${}_r\psi_s$ functions:
\begin{align}\label{def:pPq}
    \pPq{r+1}{s}{a_1,\dots,a_r}{b_1,\dots,b_s}{\qe;z} = \sum_{n=-\infty}^\infty \frac{(a_1,\dots,a_r;\qe)_n}{(b_1,\dots,b_s;\qe)_n} \left( (-1)^n \qe^{\left( \begin{smallmatrix}
        n \\ 2
    \end{smallmatrix} \right)}  \right)^{s-t} z^n
\end{align}
$q$-Gauss sum:
\begin{align}\label{eq:q-Gauss}
    {}_2\phi_1 \left( a,b;c;\qe,\frac{c}{ab} \right) = \frac{\left( \frac ca, \frac cb ; \qe \right)_\infty }{\left( c, \frac{c}{ab} ; \qe \right)_\infty }.
\end{align}
Heine's Transformation:
\begin{subequations}\label{eq:Heine_transformation}
\begin{align}
    & \pFq{2}{1}{a,b}{c}{q;z} = \frac{(b,az;q)_\infty}{(c,z,q)_\infty} \pFq{2}{1}{\frac{c}{b},z}{az}{q;b} \\
    & \pFq{2}{1}{a,b}{c}{q;z} = \frac{(\frac{c}{b},bz;q)_\infty}{(c,z,q)_\infty} \pFq{2}{1}{\frac{abz}{c},b}{bz}{q;\frac{c}{b}} \\
    & \pFq{2}{1}{a,b}{c}{q;z} = \frac{(\frac{abz}{c};q)_\infty}{(z,q)_\infty} \pFq{2}{1}{\frac{c}{a},\frac{c}{b}}{c}{q;\frac{abz}{c}} 
\end{align}
\end{subequations}
Heine's Continuous Relations:
\begin{subequations}\label{eq:Heine_continuous}
\begin{align}
    & \pFq{2}{1}{aq,b}{c}{q;z} - \pFq{2}{1}{a,b}{c}{q;z} = az\frac{1-b}{1-c} \pFq{2}{1}{aq,bq}{cq}{q;z} .
\end{align}
\end{subequations}
Ramanujan's Summation:
\begin{align}\label{eq:Ramanujan}
    \pPq{1}{1}{a}{b}{q;z} = \sum_{n\in \BZ} \frac{(a;q)_n}{(b;q)_n} z^n = \frac{(q,\frac{b}{a},az,\frac{q}{az};q)_\infty}{(b,\frac{q}{a},z,\frac{b}{az};q)_\infty}
\end{align}


\section{Colored partition}\label{sec:partition}
Let us consider a single colored partition $\m=(\m_1,\m_2,\dots)$ in the 34 direction, the boxes at the $\bj$-th column is colored by $t_{\bj-1}$. We do not yet assume the periodicity of the counting variables $t_{\bj-1}$. The pseudo measure of a colored partition $\m$ is given by 
\begin{align}\label{def:CalB}
    \CalB[\m] = \prod_{\bj=1}^\infty t_{\bj-1}^{\m^T_{\bj}} \BE \left[ P_1 \sum_{(\bi,\bj)\in \m} q_3^{l_{\bi\bj}+1}q_4^{-a_{\bi\bj}} \right]_{a_{\bi\bj}=0}
\end{align}
The combined boxes in a fixed $\bi$-th row gives the counting 
\[
    t_0 t_{1} t_{2} \cdots t_{\m_\bi-1} = \frac{w_0}{w_{\m_\bi}},~ t_\bj = \frac{w_\bj}{w_{\bj+1}}.
\]
Let us denote the difference of the number of boxes between the neighboring columns by
\[
    \k_\bj = \m_{\bj}^T - \m_{\bj+1}^T
\]
These boxes are the ones that give non-trivial factors. 
The pseudo-measure can be written in terms of $\k_\bj$ by 
\begin{align}
    \CalB[\m] = \prod_{\bj=1}^\infty \left( \frac{w_0}{w_{\bj}} \right)^{\k_\bj} \prod_{s=1}^{\k_\bj} \frac{1-q_1q_3^{\bj}}{1-q_3^{\bj}} = \prod_{\bj=1}^\infty \left( \frac{w_0}{w_{\bj}} \right)^{\k_\bj}  \frac{(q_1q_3;q_3)_{\k_\bj}}{(q_3;q_3)_{\k_{\bj}}}
\end{align}
The ensemble over all possible partition is then summing over all allowed $\k_\bj$. Using $q$-Gauss sum \eqref{eq:q-Gauss} we obtain
\begin{align}
    \CalB(\bw) = \sum_\m \CalB[\m] = \sum_{\k_\bj=0}^\infty \prod_{\bj=1}^\infty \left( \frac{w_0}{w_{\bj}} \right)^{\k_\bj}  \frac{(q_1q_3;q_3)_{\k_\bj}}{(q_3;q_3)_{\k_{\bj}}} = \prod_{\bj=1}^\infty \frac{(q_1q_3\frac{w_0}{w_{\bj}};q_3)_\infty}{(\frac{w_0}{w_{\bj}};q_3)_\infty} 
\end{align}
In particular, we have
\[
    \sum_\m \CalB[\m] f(\m^T_\bj) = \sum_\m f(t_{\bj-1}\p_{t_{\bj-1}}) \CalB[\m] = f(t_{\bj-1}\p_{t_{\bj-1}}) \sum_\m \CalB[\m] = f(t_{\bj-1}\p_{t_{\bj-1}}) \CalB(\bw),
\]
and
\[
    \sum_\m \CalB[\m] f(\k_\bj) = \sum_\m f\left( -w_{\bj}\p_{w_{\bj}} \right) \CalB[\m]= f(-w_\bj\p_{w_\bj}) \sum_\m \CalB[\m] = f(-w_\bj\p_{w_\bj}) \CalB(\bw).
\]

Imposing periodicity on $\CalB(\bw)$ with $t_n=\qe_{\o+1-n}$ (equivalently $w_n=z_{\o+1-n}$) gives
\[
    \CalB(\bw)|_{t_n=\qe_{\o+1-n}} = \prod_{\o'} \qe_{\o'}^{k_{\o+\o'}^{34}} \BE \left[ P_1 \sum_{(\bi,\bj)\in \m} q_3^{l_{\bi\bj}+1} \hat q_4^{-a_{\bi\bj}} \right]_{a_{\bi\bj}=0}
\]
Comparing to $\BB_\o$ \eqref{def:BBo}, we notice the additional contributions in $\BB_\o$ comes from $a_{\bi\bj}=N,2N,\dots$. These boxes come with the full bulk contribution. We decompose the partition $\m$ into to subpart: The "interior" part that gives net bulk $\qe$ contributions, and the boundary part that gives net fractional $z_{\o'}$ contributions. 
We conclude
\begin{align}
    \BB_\o(\bz) = \CalB(\bw)|_{w_n=z_{\o+1-n}} \times f(\qe). 
\end{align}
Here $f(\qe)$ is some function that we will write down the explicit form here. 

\section{Detail computation for $\CalA_{\o,\o'}$} \label{sec:CalA}

Let $\s_{(\bi,\bj)} = q_3^{\bi-1}q_4^{\bj-1}$. 
Our goal is to compute
\eqref{eq:qq-small-X-coeff1}:
\[
    \frac{1}{\BB_\o}[X]\langle\!\langle \CalX_\o(X) \rangle\!\rangle 
    =\frac{q_3^{-1}}{\BB_\o}\sum_\m \BB_\o[\m] \left[ - q_4^{-1}S_{\o+1}^* + (q_3-1) \sum_{(\bi,\bj)\in \m} \s_{(\bi,\bj)} \left(S_{\o+1-\bj}^* - q_4^{-1} S_{\o+2-\bj}^* \right) \right]
\]
For a given partition $\m$, we are interested in the following form of summation:
\begin{multline}
    -q_4^{-1}A_0+(q_3-1)\sum_{(\bi,\bj)\in \m} \s_{(\bi,\bj)}A_\bj - (q_3-1) \sum_{(\bi,\bj)\in \m} \s_{(\bi,\bj)} q_4^{-1} A_{\bj-1} \\
    = -q_4^{-1}A_0+\sum_{\bj=1}^{\m_1} \sum_{\bi=1}^{\m^T_\bj} (q_3-1)q_3^{\bi-1} q_4^{\bj-1} A_\bj - (q_3-1)q_3^{\bi-1}q_4^{\bj-2} A_{\bj-1} \\
    = -q_4^{-1}A_0+\sum_{\bj=1}^{\m_1} \left( q_3^{\m^T_{\bj}} - 1 \right) q_4^{\bj-1} A_\bj - \left( q_3^{\m_\bj^T}-1 \right) q_4^{\bj-2} A_{\bj-1} \\
    = - q_3^{\m_1^T} q_4^{-1}A_0 + \sum_{\bj=1}^{\m_1-1} \left( q_3^{\m^T_\bj} - q_3^{\m^T_{\bj+1}} \right) q_4^{\bj-1}A_\bj + \left(q_3^{\m^T_{\m_1}}-1 \right) q_4^{\m_1-1}A_{\m_1}
\end{multline}
We consider the ensemble:
\begin{multline}\label{eq:sum-sig}
    \sum_\m \CalB[\m] \left[ q_4^{-1} A_0 + (q_3-1)\sum_{(\bi,\bj)\in \m} \s_{(\bi,\bj)} A_\bj - (q_3-1) \sum_{(\bi,\bj)\in \m} \s_{(\bi,\bj)} q_4^{-1} A_{\bj-1} \right]\\ 
    = q_4^{-1}\left[-A_0  q_3^{t_0\p_{t_0}} + \sum_{r=1}^\infty q_4^{r} A_r \left( q_3^{t_{r-1}\p_{t_{r-1}}} - q_3^{t_r\p_{t_r}} \right) \right]\CalB(\bw).
\end{multline}
We have
\[
    \frac{1}{\CalB(\bw)}q_3^{t_r\p_{t_r}} \CalB(\bw) 
    = \prod_{\bj> r} \frac{1-t_0\cdots t_{\bj-1}}{1-q_1q_3t_0 \cdots t_{\bj-1}} = \prod_{\bj> r} \frac{1-\frac{w_0}{w_\bj}}{1-q_1q_3\frac{w_0}{w_\bj}}, 
\]
and
\[
    \frac{1}{\CalB(\bw)}(q_3^{t_{r-1}\p_{t_{r-1}}} - q_3^{t_r\p_{t_r}}) \CalB(\bw) 
    =  \frac{(q_1q_3-1)\frac{w_0}{w_r}}{1-q_1q_3\frac{w_0}{w_r}} \prod_{\bj> r}\frac{1-\frac{w_0}{w_\bj}}{1-q_1q_3\frac{w_0}{w_\bj}}.
\]

Impose periodicity $w_{\bj+N} = \qe^{-1} w_{\bj}$ and $A_{r+N}=A_r$. Denote $r=n+Nl$, $n=1,\dots,N$. 
\begin{multline}
    \frac{1}{\CalB(\bw)}\left[ -A_0q_3^{t_0\p_{t_0}}+\sum_{r=1}^\infty q_4^{r} A_r (q_3^{t_{r-1}\p_{t_{r-1}}} - q_3^{t_r\p_{t_r}}) \right] \CalB(\bw) \Bigg|_{w_{\bj+N} = \qe^{-1} w_\bj} \\
    = \frac{(\qe;\qe)_\infty}{(q_4^{-1}\qe;\qe)_\infty} \prod_{k=1}^{N-1} \frac{\left(\frac{w_0}{w_k};\qe\right)_\infty }{\left( q_4^{-1}\frac{w_0}{w_k};\qe\right)_\infty }A_0 \\
    -P_4^*\sum_{n=1}^{N} q_4^n A_n \frac{w_0}{w_n} \frac{\prod\limits_{k=n+1}^{N}(\frac{w_0}{w_k};\qe)_\infty \prod\limits_{k=1}^n (\frac{w_0}{w_k}\qe^{1};\qe)_\infty }{\prod\limits_{k=n}^{N}(q_1q_3\frac{w_0}{w_k};\qe)_\infty \prod\limits_{k=1}^{n-1} (q_1q_3\frac{w_0}{w_k}\qe^{1};\qe)_\infty} \sum_{l=0}^\infty q_4^{Nl}\qe^l \frac{\prod\limits_{k=n}^{N}(q_4^{-1}\frac{w_0}{w_k};\qe)_l \prod\limits_{k=1}^{n-1} (q_4^{-1}\frac{w_0}{w_k}\qe^{1};\qe)_l}{\prod\limits_{k=n+1}^{N-1}(\frac{w_0}{w_k};\qe)_l \prod\limits_{k=0}^n (\frac{w_0}{w_k}\qe^{1};\qe)_l } \\
    = -\frac{(\qe;\qe)_\infty}{(q_4^{-1}\qe;\qe)_\infty}  \prod_{k=1}^{N-1} \frac{(\frac{w_0}{w_k};\qe)_\infty}{(q_4^{-1}\frac{w_0}{w_k};\qe)_\infty} \sum_{n=1}^N A_n \CalA_n \\
\end{multline}
where
\begin{multline*}
    \CalA_n = P_4^* q_4^n \frac{w_0}{w_n} \frac{\prod\limits_{k=1}^{n-1}(1-q_4^{-1}\frac{w_{0}}{w_k})}{\prod\limits_{k=1}^n(1-\frac{w_0}{w_k})} \pFq{N}{N-1}{\left\{q_4^{-1}\frac{w_0}{w_k}\qe^{\d_{k<n}}\right\}_{k=1}^{N-1},q_4^{-1}\qe}{\left\{\frac{w_0}{w_n}\qe^{\d_{k\leq n}}\right\}_{k=1}^{N-1}}{\qe;q_4^N\qe} ,~ n=1,\dots,N-1\\
    \CalA_0 = \pFq{N}{N-1}{\left\{q_4^{-1}\frac{w_0}{w_k}\right\}_{k=1}^{N-1},q_4^{-1}}{\left\{\frac{w_0}{w_n}\right\}_{k=1}^{N-1}}{\qe;q_4^N\qe}
\end{multline*}
Identify $w_n = z_{\o+1-n}$,
$A_n = \langle\!\langle S^*_{\o+1-n} \rangle\!\rangle$ for $\CalX_\o$ $qq$-character expansion \eqref{eq:qq-small-X-coeff1}:
\begin{align}
    \frac{1}{\BB_\o}[X]\langle\!\langle \CalX_\o(X) \rangle\!\rangle = - q_3^{-1}q_4^{-1}\frac{(\qe;\qe)_\infty}{(q_4^{-1}\qe;\qe)_\infty} \prod\limits_{k=1}^{N-1} \frac{ (\frac{z_{\o+1}}{z_{\o+1-k}};\qe)_\infty }{(q_4^{-1}\frac{z_{\o+1}}{z_{\o+1-k} };\qe)_\infty}  \sum_{n=0}^{N-1} \CalA_{\o+1,\o+1-n} \langle\!\langle S_{\o+1-n}^* \rangle\!\rangle ,~
\end{align}
where the coefficients $\CalA_{\o+1,\o+1-n}$ are given by
\begin{multline}
    \CalA_{\o+1,\o+1-n} = q_4^n\frac{z_{\o+1}}{z_{\o+1-n}}  
    \frac{\prod\limits_{k=1}^{n-1}\left(1-q_4^{-1}\frac{z_{\o+1}}{z_{\o+1-k}}\right)}{\prod\limits_{k=1}^n\left( 1-\frac{z_{\o+1}}{z_{\o+1-k}}\right)}
    \\
    \times P_4 ^*\pFq{N}{N-1}{\left\{ q_4^{-1}\frac{z_{\o+1}}{z_{\o+1-k}} \qe^{\d_{k<n}} \right\}_{k=1}^{N-1},q_4^{-1}\qe }{\left\{ \frac{z_{\o+1}}{z_{\o+1-k}} \qe^{\d_{k\leq n}} \right\}_{k=1}^{N-1}}{\qe;q_4^N\qe} ,~ n\neq 0 \\
    \CalA_{\o+1,\o+1}=
    \pFq{N}{N-1}{\left\{ q_4^{-1}\frac{z_{\o+1}}{z_{\o+1-k}} \right\}_{k=1}^{N-1}, q_4^{-1}}{\left\{ \frac{z_{\o+1}}{z_{\o+1-k}} \right\}_{k=1}^{N-1}}{\qe;q_4^N\qe}. 
\end{multline}


\newpage
\bibliographystyle{utphys}
\bibliography{reference}

\end{document}